\documentclass[twocolumn]{aastex702}

\shorttitle{Symbiotic Binary in Sgr}
\shortauthors{Anguiano et al.}
\begin{document}

\title{Sgr~S1: Evidence for the First Symbiotic Binary in the Sagittarius Dwarf Spheroidal Galaxy}

\author{Borja Anguiano}
\altaffiliation{Ramón y Cajal Fellow}
\affiliation{Centro de Estudios de Física del Cosmos de Aragón (CEFCA),
Plaza San Juan 1, 44001 Teruel, Spain}
\email[show]{banguiano@cefca.es}

\author{Ada Nebot Gómez-Morán}
\affiliation{Université de Strasbourg, CNRS, Observatoire astronomique de Strasbourg,
UMR 7550, F-67000 Strasbourg, France}
\email[]{ada.nebot@astro.unistra.fr}

\author{Yanbo Pan}
\affiliation{Department of Astronomy, University of Virginia,
530 McCormick Road, Charlottesville, VA 22904, USA}
\email[]{war8sk@virginia.edu}

\author{Carles Badenes}
\affiliation{Department of Physics and Astronomy and Pittsburgh Particle Physics,
Astrophysics and Cosmology Center (PITT PACC), University of Pittsburgh,
3941 O'Hara Street, Pittsburgh, PA 15260, USA}
\email[]{badenes@pitt.edu}

\author{Steven R. Majewski}
\affiliation{Department of Astronomy, University of Virginia,
530 McCormick Road, Charlottesville, VA 22904, USA}
\email[]{srm4n@virginia.edu}

\begin{abstract}
We present evidence that Sgr~S1 is a symbiotic binary.
If confirmed, it would be the first such system identified
in the Sagittarius dwarf spheroidal galaxy. We identify this carbon giant from the APOGEE--GALEX--\textit{Gaia}
Catalog for its ultraviolet (UV) excess. We combine
12 radial velocities spanning 11.1~yr with 62 transit-averaged along-scan positions from \textit{Gaia} Data Release~4 to derive the orbital parameters of the binary. Including astrometry increases the posterior probability of an orbital period between 1300 and 2100~days from 45\% to 77\%. We find two families of orbital solutions
with median periods of $1468^{+40}_{-35}$ and
$1758^{+110}_{-96}$~days. The corresponding minimum
companion masses of $0.44^{+0.21}_{-0.15}$ and
$0.48^{+0.19}_{-0.16}\,M_\odot$ are consistent with
a white dwarf. Optical spectra obtained in 2010 and 2021
show strong, double-peaked H$\alpha$ emission but no
unambiguous high-ionization lines. Using the H$\alpha$ equivalent width of $-33.3\pm1.9$~\AA\ and the model pseudocontinuum, we estimate the line luminosity to be $\simeq3.7\,L_\odot$.A model atmosphere at a temperature of $16{,}900$~K reproduces the GALEX far-UV flux for a bolometric luminosity of $154\pm34\,L_\odot$.
Even if the surrounding gas at $10^4$~K absorbed all 
hydrogen-ionizing photons emitted by a blackbody with these
parameters, the resulting H$\alpha$ luminosity would be only
$0.13\pm0.03\,L_\odot$. The inferred
line luminosity exceeds this prediction by a factor
of $\simeq28$. Although the UV and optical observations
are not contemporaneous and optical depth effects may
be important, this discrepancy suggests that the UV
continuum may conceal a hotter ionizing source.
\end{abstract}


\section{Introduction}\label{sec:intro}

In most symbiotic binaries, a white dwarf accretes material
lost by a red giant \citep{2021MNRAS.505.6121M}. Radiation
from the hot component ionizes part of the wind of the
giant, producing the rich emission-line spectra characteristic
of many of these systems \citep[e.g.,][]{2000A&AS..146..407B}.
However, the properties of the hot component inferred from
the ultraviolet (UV) continuum do not always account for
the observed nebular emission. In a study of the spectral
energy distributions of 21 S-type symbiotic binaries,
\citet{2005A&A...440..995S} found that the models fitted
to the quiescent UV spectra of AX~Per and V443~Her
predicted too few ionizing photons to explain the observed
nebular emission. In both systems, a hotter region may
be hidden from the observer.

The orbital properties of symbiotic binaries provide
independent constraints on the mechanism of mass transfer.
In particular, comparing the radius of the giant with that of its Roche
lobe helps us distinguish between direct Roche-lobe
overflow and accretion from a stellar wind, including
wind Roche-lobe overflow (WRLOF)
\citep[e.g.,][]{2007ASPC..372..397M,2012BaltA..21...88M}.
For symbiotic binaries in nearby galaxies, the independently
determined distance to the host galaxy allows us to estimate
the radius of the giant from its bolometric flux and effective
temperature. Estimating its Roche-lobe radius, in turn,
requires constraints on the orbital separation and mass ratio. Such constraints remain scarce. Of the 71 confirmed
extragalactic symbiotic binaries compiled by
\citet{2026ApJS..285...45M}, only 17 have orbital period
estimates, most of which are based on photometric variability. The only system in this sample with a
published spectroscopic orbit is Draco~C1, a carbon
giant with a hot companion in the Draco dwarf spheroidal
galaxy. Using 43 APOGEE radial velocities,
\citet{2020ApJ...900L..43L} measured an orbital period
of 1220~days and found that the carbon giant lies well
within its Roche lobe. They proposed that mass transfer
occurs through wind Roche-lobe overflow.

\begin{figure}
    \centering
    \includegraphics[width=\columnwidth]{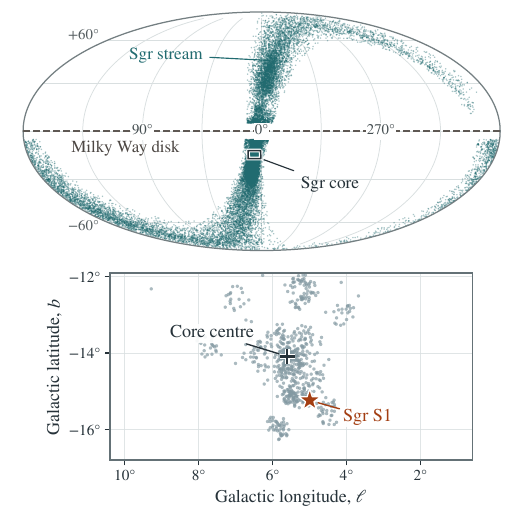}
    \caption{The sky position of Sgr~S1 in Galactic coordinates. In the upper panel, Sagittarius
    red giant candidates from \citet{2021MNRAS.501.2279V} trace the
    tidal stream. The dashed line marks the Milky Way midplane
    ($b=0^\circ$). The gap around the plane reflects the catalogue
    selection ($|b|>5^\circ$). The lower panel enlarges the boxed
    region and shows APOGEE core members from \citet{2020ApJ...889...63H}
    in grey. The orange star marks Sgr~S1, $1.30^\circ$ from the
    adopted core centre (cross).}
    \label{fig:sgrc1-location}
\end{figure}

In our search for white dwarf binaries across the
Hertzsprung--Russell diagram, we combined near-infrared
spectroscopy from APOGEE with UV photometry from GALEX
and astrometry and photometry from \textit{Gaia}
\citep{2022AJ....164..126A}. Among the sources in the
APOGEE--GALEX--\textit{Gaia} Catalog (AGGC), we identified
2MASS~J18585497$-$3128307 (hereafter Sgr~S1), a carbon
giant in the core of the Sagittarius dwarf spheroidal
galaxy (Figure~\ref{fig:sgrc1-location}).
Previously classified as a carbon star by
\citet[][their star~260]{2012MNRAS.427.2647M},
Sgr~S1 has an unusually blue GALEX color,
$\mathrm{FUV}-\mathrm{NUV}=0.438\pm0.075$~mag,
for a giant with an effective temperature below 4000~K.
Optical spectra obtained more than a decade apart also
show strong, double-peaked H$\alpha$ emission \citep{2012MNRAS.427.2647M}.
To our knowledge, no symbiotic binary has yet been
confirmed in Sagittarius \citep[see][]{2026ApJS..285...45M}.

In this Letter, we investigate whether Sgr~S1 is a
symbiotic binary. We combined radial velocities from optical and near-infrared
spectra spanning 11.1~yr with individual along-scan
astrometric measurements from \textit{Gaia} Data Release~4
to constrain the orbit of the carbon giant. We also investigated the origin of the
UV excess and its relation to the optical emission lines.
Both GALEX passbands lie longward of the Lyman limit,
leaving the hydrogen-ionizing continuum unobserved.
We therefore use the H$\alpha$ luminosity to test
whether a source with the temperature and luminosity
adopted to reproduce the observed far-UV flux can supply
the ionizing photons required by the gas.

\section{Data and Methods}\label{sec:methods}

We analyzed three APOGEE \citep{2017AJ....154...94M} $H$-band visit spectra of 2M18585497$-$3128307 (hereafter Sgr~S1), a carbon giant in the core of the Sagittarius dwarf spheroidal galaxy \citep{2012MNRAS.427.2647M,2020ApJ...889...63H}. The SDSS-IV/APOGEE-2S survey \citep{2021AJ....162..303S} observed the star in the SGRC-3 field with the APOGEE-S spectrograph on the 2.5~m du Pont telescope at Las Campanas Observatory. The spectra cover $1.51$--$1.70\,\mu\mathrm{m}$ at a resolving power of $R \simeq 22{,}500$ \citep{2019PASP..131e5001W}. From the combined spectrum, SDSS Data Release~17 \citep{2022ApJS..259...35A} reports $T_{\rm eff}=3976$~K, $\log g=0.43$, and $[\mathrm{M/H}]=-1.52$. Between the first and last visits, separated by 111.7~days, the barycentric radial velocity increased from $+133.2$ to $+135.9\,\mathrm{km\,s^{-1}}$, a net change of $2.7\, \mathrm{km\,s^{-1}}$. We complemented the APOGEE data with four pipeline-reduced optical spectra of Sgr~S1 obtained with VLT/FLAMES-GIRAFFE in MEDUSA mode \citep{2002Msngr.110....1P}. All four exposures were taken during September 2010 as part of the Sagittarius core survey of \citet{2012MNRAS.427.2647M} under ESO program 385.D-0430(A). The four settings together span 573--725\,nm. Two of them, LR06 and HR14B, cover H$\alpha$ at resolving powers of $R\simeq8{,}100$ and $35{,}000$, respectively, as reported in the ESO data products.

Las Cumbres Observatory (LCO) obtained two 3600~s spectra of Sgr~S1 with its 1~m telescopes under program UTX2021B-001, one at Sutherland on August 2021 and one at Cerro Tololo on October 2021. Both observations used the Network of Robotic Echelle Spectrographs (NRES), which covers 380--860\,nm at a nominal resolving power of $R\simeq53{,}000$ \citep{2013PASP..125.1031B,2018SPIE10702E..6CS}. Individual orders in the BANZAI-NRES extraction of the August spectrum yielded inconsistent radial velocities, so we used only the October spectrum to examine H$\alpha$ emission and measure the photospheric velocity shift. We recalculated the barycentric correction using the Gaia position of Sgr~S1 and masked H$\alpha$ before cross-correlating five photospheric orders with the 2010 GIRAFFE spectra. We measured $v_{\rm NRES}-v_{\rm GIRAFFE}=-6\pm1\,\mathrm{km\,s^{-1}}$(see Appendix~\ref{app:rv_offsets}).

\begin{figure*}[t]
    \centering
    \includegraphics[width=\textwidth]{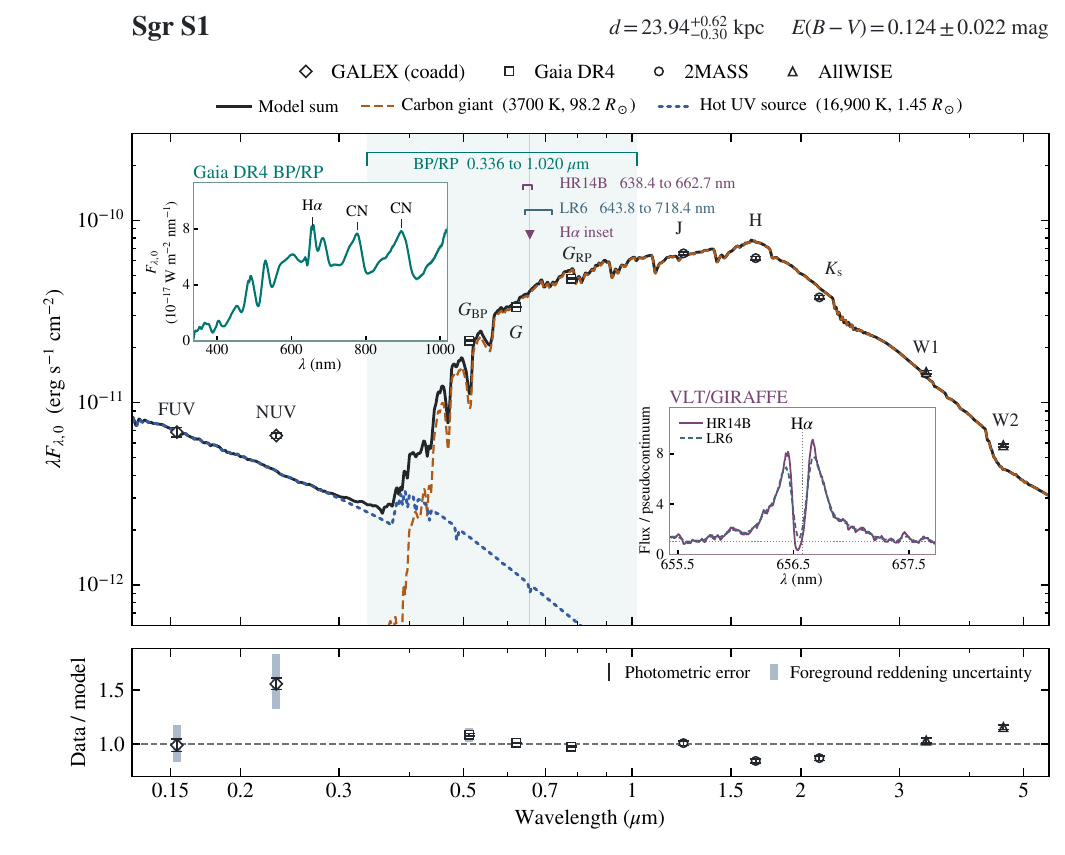}
    \caption{
    Extinction-corrected spectral energy distribution of Sgr~S1
    from GALEX, Gaia DR4, 2MASS, and AllWISE. The solid curve
    is the sum of the models for a
    %the 
    $3700$~K carbon giant
    (dashed orange) and a 
    %the 
    $16\,900$~K hot UV source (dotted blue).
    The GALEX measurements combine two visits. The left inset
    shows the Gaia BP/RP spectrum with H$\alpha$ and two CN
    bandheads marked. The right inset shows the double-peaked
    H$\alpha$ profile in the VLT/GIRAFFE HR14B and LR6 spectra,
    each normalized to its local pseudocontinuum. The lower
    panel shows the ratio of the extinction-corrected flux to
    the synthetic flux in each passband. Black bars indicate
    the photometric uncertainties and pale bars show the
    effect of varying the foreground reddening by $1\sigma$.
    \label{fig:SED}}
\end{figure*}

We used individual astrometric measurements of Sgr~S1
(source ID 6760078069191098752) from \textit{Gaia}
Data Release~4 \citep{GaiaDR4,Hernandez2026Astrometry}.
Each transit provides a one-dimensional measurement of
the position of the system's photocentre along the
instantaneous scan direction. We combine the
544 accepted CCD measurements within each transit using inverse-variance
weights, obtaining 62 along-scan positions over 1689~days with a median
formal uncertainty of 0.059~mas per transit. The Radial Velocity
Spectrometer obtained 26 spectra covering the \ion{Ca}{2} triplet
(846--870~nm, $R\simeq11{,}500$) \citep{Blomme2026RVS}. Six transits
between 2015 April and 2019 April have valid catalogue radial velocities,
with uncertainties ranging from 4.9 to 14.2~$\mathrm{km\,s^{-1}}$.
We measured a seventh velocity from the 2018 August 28 spectrum using
an empirical template constructed from other transits of Sgr~S1. We also use the flux-calibrated
mean BP/RP spectrum to characterize the spectral energy distribution
over 336--1020~nm \citep{Montegriffo2026XP}.

\subsection{Spectral Energy Distribution}

We use GALEX, Gaia DR4, 2MASS, and AllWISE photometry
\citep{2007ApJS..173..682M,GaiaDR4,2006AJ....131.1163S,2013wise.rept....1C}
to characterize the spectral energy distribution (SED) of
Sgr~S1 from 0.15 to $4.6\,\mu{\rm m}$ (Figure~\ref{fig:SED}).
We adopt the StarHorse distance of $23.94^{+0.62}_{-0.30}$~kpc
\citep{2023A&A...673A.155Q}. Along this sightline, the
three-dimensional dust map of \citet{2025ApJS..280...15W}
levels off by 3~kpc. We derive a foreground reddening of
$E(B-V)=0.124\pm0.022$
%~mag 
and calculate the extinction in
each passband using the sum of the two scaled model spectra
and the extinction law of \citet{2023ApJ...950...86G}
with $R_V=3.1$.

\begin{figure*}[t]
    \centering
    \includegraphics[width=\textwidth]{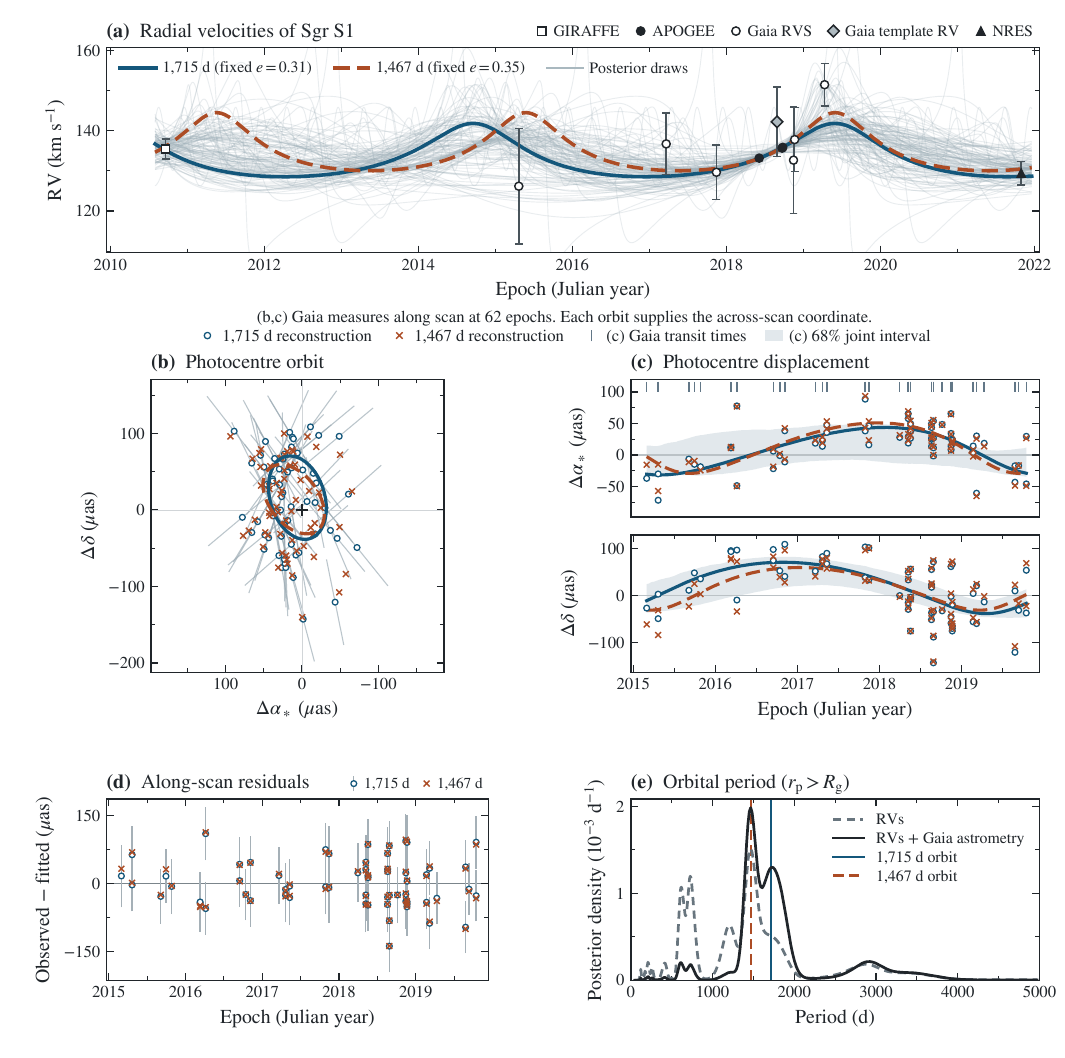}
    \caption{
    Orbital constraints on Sgr~S1 from 12 radial velocities
    and 62 Gaia DR4 astrometric transits.
    (a) Representative orbital solutions with $P=1715$~d and
    $e=0.31$ (solid blue) and $P=1467$~d and $e=0.35$
    (dashed orange). The faint curves show model predictions for 128 sets of parameters drawn from the joint posterior distribution.
    (b,c) Photocentre orbits on the sky and their east and
    north offsets over time. At each transit, the blue circle
    and orange cross share the same along-scan measurement.
    Each orbital model supplies the corresponding across-scan
    coordinate. Shading in (c) encloses the central 68\%
    interval of the joint posterior at each epoch.
    (d) Along-scan residuals for both solutions. Error bars
    in (b) and (d) show the formal $1\sigma$ uncertainty
    once per transit.
    (e) Period distributions from the RVs alone (gray dashed)
    and the joint fit (black), both requiring
    $a(1-e)>R_{\rm g}$. Vertical lines mark the two
    illustrated periods.
    \label{fig:orbit}}
\end{figure*}

The carbon giant dominates the optical and infrared flux,
with prominent CN bands in the Gaia BP/RP spectrum
\citep{Montegriffo2026XP}. APOGEE DR17
\citep{2022ApJS..259...35A} reports $T_{\rm eff}=3976$~K
and $[\mathrm{M/H}]=-1.52$~dex, although the ASPCAP solution
carries the \texttt{COLORTE\_WARN} flag. We fitted
carbon-enhanced BOSZ/MARCS atmospheres
\citep{2024A&A...688A.197M} with $[\mathrm{M/H}]=-1.5$ and
$[\mathrm{C/M}]=+0.5$. We fitted both component
normalizations simultaneously, adopting the dust-map
reddening and its uncertainty as a Gaussian prior and
excluding the GALEX NUV flux. The broadband photometry
favors $T_{\rm eff}=3760\pm85$~K, while replacing the BP
and RP magnitudes with the flux-calibrated BP/RP spectrum
gives $3680\pm40$~K. We therefore adopt $3700$~K.

Fixing the reddening at $E(B-V)=0.124$
%~mag 
and refitting
both normalizations, we obtain $R_{\rm g}=98.2\pm3.1\,R_\odot$
and a bolometric luminosity of
$L_{\rm g}\simeq1.6\times10^3\,L_\odot$ at the StarHorse
distance. Combining this radius with the calibrated APOGEE
surface gravity, $\log g=0.428\pm0.044$ (cgs), gives
$M_{\rm g}=gR_{\rm g}^2/G=0.94\pm0.11\,M_\odot$.
We propagated the uncertainties in the SED normalization,
reddening, distance, and surface gravity through Monte Carlo
sampling. These formal uncertainties are conditional on the
adopted atmosphere.

The GALEX fluxes lie well above the giant's photospheric
emission. A $16\,900$~K ATLAS9 atmosphere
\citep{2003IAUS..210P.A20C} gives an equivalent emitting
radius of $1.45\,R_\odot$ and a bolometric luminosity of
$\simeq1.5\times10^2\,L_\odot$. The composite model reproduces
the coadded FUV flux to within 1\%, while the NUV flux exceeds the prediction by 56\%. The excess is present in both GALEX visits, which differ by $0.18\pm0.08$~mag. Accreting material may contribute to this light, so the inferred radius and luminosity characterize the region producing the UV continuum.

\subsection{Orbital Constraints from Radial Velocities and Astrometry}
\label{sec:orbit}

We jointly fit a Keplerian orbit to 12 radial velocities (RVs)
and 62 \textit{Gaia} DR4 along-scan positions following the
\texttt{harv} formulation \citep{PriceWhelan2026harv}. We assume
that the $G$-band photocentre follows the carbon giant and use
the StarHorse distance distribution \citep{2023A&A...673A.155Q}
to set the angular scale of its orbit. We marginalize over
position, proper motion, annual parallax, and colour term, and
propagate the RV zero-point uncertainties from
Appendix~\ref{app:rv_offsets}. We adopt isotropic orientations
and priors uniform in $\log P$ over 50--5000~d and in
eccentricity over $0\leq e<1$. For $M_{\rm g}=0.94\,M_\odot$,
we require $a(1-e)>R_{\rm g}$, where $a$ is the semimajor axis
of the relative orbit and
$R_{\rm g}=98.2\,R_\odot\,(d/23.94\,{\rm kpc})$.

Including \textit{Gaia} astrometry increases the probability that the orbital period is 
%of orbital periods 
between 1300 and 2100~d from 45\% to 77\%
(Figure~\ref{fig:orbit}e). However, two distinct solutions
remain. The intervals 1300--1600 and 1600--2100~d contain
36\% and 41\% of the joint posterior, respectively. Within
these intervals, we find $P=1468^{+40}_{-35}$~d and
$1758^{+110}_{-96}$~d, with corresponding eccentricities of
$0.35^{+0.29}_{-0.24}$ and $0.31^{+0.27}_{-0.21}$.
We report posterior medians and central 68\% credible
intervals. Longer periods remain possible, with 16\% of
the posterior above 2300~d.

Figure~\ref{fig:orbit} illustrates both solutions. We fix
the periods at 1467 and 1715~d and the eccentricities at
their respective posterior medians, and refit the remaining
orbital parameters. Both solutions reproduce the
\textit{Gaia} astrometry with similar along-scan rms residuals
of 51.5 and 50.8~$\mu$as, respectively.

Marginalizing over all periods, we obtain an RV semiamplitude
of $K_{\rm g}=7.2^{+3.5}_{-2.3}\,\mathrm{km\,s^{-1}}$ and
$e=0.35^{+0.27}_{-0.24}$. The circular and eccentric models
have comparable Bayesian evidence
($Z_{\rm circ}/Z_{\rm ecc}=0.94$), so the available data
do not establish a nonzero eccentricity. For comparison,
43 APOGEE velocities of Draco~C1, a symbiotic binary hosting
a carbon giant in the Draco dSph, yield
$P=1220.0^{+3.7}_{-3.5}$~d and $e=0.1906^{+0.0076}_{-0.0078}$
\citep{2020ApJ...900L..43L}.

\subsection{Optical Emission Lines}
\label{sec:emission}

\begin{figure}
    \centering
    \includegraphics[width=\columnwidth]{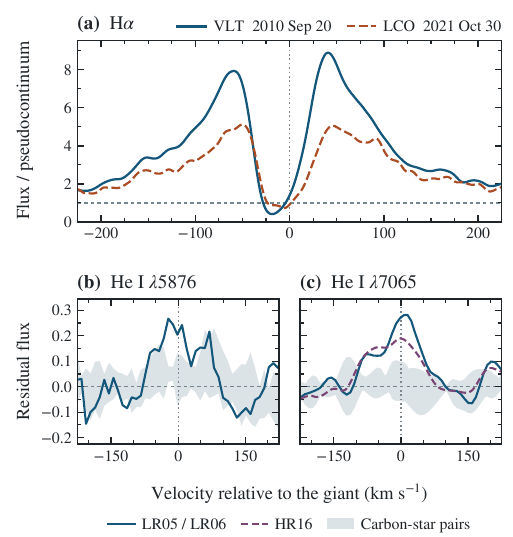}
    \caption{Optical emission lines of Sgr~S1 in the rest frame
    of the carbon giant. (a) H$\alpha$ profiles from VLT/GIRAFFE
    HR14B and LCO/NRES, normalized to their local pseudocontinua.
    Eight masked NRES pixels were linearly interpolated for
    display. (b,c) Median residuals around \ion{He}{1}
    $\lambda\lambda5876,7065$ after subtracting the spectra of
    the comparison carbon stars. The grey bands show the range
    of residuals obtained by subtracting the comparison stars
    from one another. Both panels are shown at a common
    resolving power of $R=6600$.}
    \label{fig:emission}
\end{figure}

Both VLT/GIRAFFE spectra covering H$\alpha$, obtained on
2010 September 20, show double-peaked emission
(Figure~\ref{fig:SED}). We observe a similar profile in the
LCO/NRES spectrum obtained on October 30, 2021, 11.1~years later
(Figure~\ref{fig:emission}a). We measure peak separations
of approximately 100 and $96\,\mathrm{km\,s^{-1}}$ in the
HR14B and NRES spectra, respectively. The equivalent width of H$\alpha$
 measured in the HR14B spectrum is $-33.3\pm1.9$~\AA{}.
For NRES, we obtain $-28$~\AA{} from pipeline extraction
and $-33$~\AA{} from our independent extraction with a fit
local background. The difference between the two extractions
is comparable to the apparent change in equivalent width
between epochs. We therefore cannot establish a significant
change in the strength of the H$\alpha$ emission.

If the H$\alpha$ emission originates in a Keplerian accretion
disk, the observed peak separation implies a projected
rotational velocity of $\simeq50\,\mathrm{km\,s^{-1}}$
\citep{1994MNRAS.269....1R}. However, self-absorption in the
photoionized wind of the giant can also produce double-peaked
emission profiles \citep{1997A&A...319..166S}.

The prominent molecular absorption bands in the spectra of
carbon stars complicate the identification of weaker emission
lines. To search for \ion{He}{1} emission, we compared the
spectrum of Sgr~S1 with those of other carbon stars in
Sagittarius observed with the same GIRAFFE settings
\citep{2012MNRAS.427.2647M}. We used three carbon stars as
photospheric templates around \ion{He}{1} $\lambda5876$ and
two around $\lambda7065$. After subtracting each template,
we find excess flux in Sgr~S1 at both wavelengths, irrespective
of the comparison star used (Figure~\ref{fig:emission}b,c).

Differences in the strength of the molecular absorption
bands between Sgr~S1 and the comparison stars could produce
similar residuals. To assess this possibility, we repeated
the same analysis using each comparison star in turn as
a template for the others. We fitted a Gaussian profile
at the expected wavelength of each \ion{He}{1} line,
assuming an intrinsic FWHM of $80\,\mathrm{km\,s^{-1}}$.
At both wavelengths, the excess measured in Sgr~S1 exceeds
the largest absolute residual measured between any pair of
comparison stars. Moreover, we observe the $\lambda7065$
feature in both the LR06 and HR16 spectra. Given the small
number of carbon stars available for this comparison, we
regard both \ion{He}{1} identifications as tentative.

The presence of double-peaked H$\alpha$ emission at two
epochs separated by more than a decade, together with the
possible \ion{He}{1} emission and the UV excess, supports
a symbiotic interpretation of Sgr~S1. However, we find no
unambiguous high-ionization emission lines that would
establish its classical spectroscopic classification
\citep{2000A&AS..146..407B}.

\section{Discussion and Conclusions}\label{sec:discussion}

The stellar and orbital parameters of Sgr~S1 are summarized
in Table~\ref{tab:sgrc1}. The carbon giant dominates the
optical and infrared SED, with a luminosity of
$1630\pm100\,L_\odot$, remarkably close to the characteristic
luminosity of $1600\pm200\,L_\odot$ found for red giants in
S-type symbiotic binaries \citep{2005A&A...440..995S}.
Moreover, we measure $K_s-W3=0.57\pm0.11$,
%~mag, 
well below
the $K_s-W3=1.93$
%~mag 
division between stellar and dusty
symbiotic systems \citep{2019MNRAS.483.5077A}. These
properties favor an S-type classification, although the
upper limit on the W4 flux does not exclude a modest
infrared excess.

\begin{deluxetable}{lccc}[!htbp]
\tabletypesize{\footnotesize}
\setlength{\tabcolsep}{3pt}
\renewcommand{\arraystretch}{1.25}
\tablecaption{Stellar and orbital parameters of Sgr~S1
\label{tab:sgrc1}}
\tablehead{
\colhead{Parameter} &
\colhead{Value} &
\colhead{Unit} &
\colhead{Source}}
\startdata
\multicolumn{4}{c}{\textit{Carbon giant}} \\
$T_{\rm eff,g}$ & $3760\pm85$ & K & Photometry \\
$T_{\rm eff,g}$ & $3680\pm40$ & K & SED with BP/RP \\
$\log g$ & $0.428\pm0.044$ & cgs & APOGEE DR17 \\
$[\mathrm{M/H}]$ & $-1.521\pm0.014$ & dex & APOGEE DR17 \\
$[\mathrm{C/Fe}]$ & $+0.585\pm0.027$ & dex & APOGEE DR17 \\
$L_{\rm g}$ & $1630\pm100$ & $L_\odot$ & SED \\
$R_{\rm g}$ & $98.2\pm3.1$ & $R_\odot$ & SED \\
$M_{\rm g}$ & $0.94\pm0.11$ & $M_\odot$ & $gR_{\rm g}^{2}/G$ \\
\hline
\multicolumn{4}{c}{\textit{Hot UV source}} \\
$R_{\rm eq}$ & $1.45\pm0.16$ & $R_\odot$ & SED \\
$L_{\rm bol,UV}$ & $154\pm34$ & $L_\odot$ & SED \\
\hline
\multicolumn{4}{c}{\textit{Reddening and distance}} \\
$E(B-V)$ & $0.124\pm0.022$ & mag & Wang et al.\ (2025) \\
$d$ & $23.94^{+0.62}_{-0.30}$ & kpc & StarHorse \\
\hline
\multicolumn{4}{c}{\textit{Joint fit to the radial velocities and Gaia astrometry}} \\
\hline
Parameter & $1300$--$1600$~d & $1600$--$2100$~d & Unit \\
\hline
Probability
& $36.2\pm1.0$
& $41.1\pm1.3$
& \% \\
$P$
& $1468^{+40}_{-35}$
& $1758^{+110}_{-96}$
& d \\
$e$
& $0.35^{+0.29}_{-0.24}$
& $0.31^{+0.27}_{-0.21}$
& $\cdots$ \\
$K_{\rm g}$
& $7.2^{+3.8}_{-2.3}$
& $7.1^{+2.9}_{-2.1}$
& km\,s$^{-1}$ \\
$\gamma$
& $+133.5^{+2.4}_{-2.2}$
& $+134.2^{+1.7}_{-1.6}$
& km\,s$^{-1}$ \\
$M_{2,\min}$
& $0.44^{+0.21}_{-0.15}$
& $0.48^{+0.19}_{-0.16}$
& $M_\odot$ \\
$a_{\min}$
& $2.81^{+0.13}_{-0.10}$
& $3.22^{+0.18}_{-0.19}$
& au
\enddata
\tablecomments{The second $T_{\rm eff,g}$ estimate replaces
the BP and RP magnitudes with the Gaia BP/RP spectrum.
APOGEE uncertainties are formal and the ASPCAP solution
carries the \texttt{COLORTE\_WARN} flag.
The uncertainties in both radii, both luminosities and
$M_{\rm g}$ assume $T_{\rm eff,g}=3700$~K,
$T_{\rm UV}=16{,}900$~K and a giant atmosphere with
$[\mathrm{M/H}]=-1.5$ and $[\mathrm{C/M}]=+0.5$.
$R_{\rm eq}$ is the equivalent radius of the UV-emitting
region. The probabilities refer to the full posterior. Orbital parameters are medians and central 68\% credible
intervals within each period range. The systemic velocity
$\gamma$ is on the APOGEE scale. We derive the minimum
companion mass $M_{2,\min}$ and relative semimajor axis
$a_{\min}$ for $i=90^\circ$ and $M_{\rm g}=0.94\,M_\odot$.}
\end{deluxetable}

Both orbital solutions would place Sgr~S1 among the
longer-period S-type symbiotics. Only about 20\% of S-type
systems with known orbital periods have $P>1100$~d
\citep{2026ApJS..285...45M}. The minimum companion masses
of 0.44 and $0.48\,M_\odot$ are consistent with a white
dwarf companion. Adopting $M_2=0.6\,M_\odot$, the median
white dwarf mass in symbiotic binaries, and assuming
circular orbits, the giant fills approximately 37\% and
33\% of its Roche lobe for the 1468 and 1758~d solutions,
respectively \citep{1983ApJ...268..368E}. This geometry
favors accretion from the wind of the carbon giant, as
proposed for Draco~C1 \citep{2020ApJ...900L..43L},
although the uncertainty in eccentricity limits our
constraints on the separation at periastron. The double-peaked H$\alpha$ emission observed 11.1~yr
apart and the possible \ion{He}{1} emission
(Section~\ref{sec:emission}) provide evidence for ionized
gas in the system. An interesting question is whether
the hot component inferred from our SED analysis can
account for the observed H$\alpha$ emission. Combining
the HR14B equivalent width with the local pseudocontinuum
predicted by our SED model, we estimate
$L_{\rm H\alpha}\simeq3.7\,L_\odot$. For comparison,
a blackbody with $T=16{,}900$~K and $L=154\,L_\odot$
would produce only $\simeq0.13\,L_\odot$ in H$\alpha$
under Case~B recombination\footnote{Case~B assumes that
Lyman-series photons are reabsorbed locally, while Balmer
photons escape freely \citep{1938ApJ....88...52B}.}
at $10^4$~K, even if all hydrogen-ionizing photons were
absorbed \citep{1995MNRAS.272...41S}.

Under these assumptions, the observed H$\alpha$ emission
requires approximately 28 times as many hydrogen-ionizing
photons as the blackbody provides. Interestingly, this
ratio is independent of the adopted distance, since both
the inferred and predicted H$\alpha$ luminosities scale
as $d^2$ for a fixed fit to the observed SED. Although
the GALEX photometry and the GIRAFFE spectra were obtained
four years apart and optical depth effects may be important,
the magnitude of this discrepancy suggests that the gas
may be exposed to a considerably hotter source than we
infer from the UV continuum. A similar discrepancy between
the ionizing photon flux inferred from the UV continuum
and that required to explain the nebular emission was
found by \citet{2005A&A...440..995S} in the S-type
symbiotic binaries AX~Per and V443~Her.

Draco~C1 exhibits strong \ion{He}{2} $\lambda4686$
emission and supersoft X-rays consistent with nuclear
burning on the surface of a white dwarf
\citep{1982ApJ...254..507A,2018MNRAS.473..440S}.
In Sgr~S1, the low signal-to-noise ratio of the NRES
spectrum around $\lambda4686$ prevents us from placing
a stringent constraint on the strength of this line.
We therefore cannot distinguish between a system powered
solely by accretion and one sustaining hydrogen shell
burning \citep{2021MNRAS.505.6121M}. Deep blue spectroscopy
covering \ion{He}{2} $\lambda4686$, together with
contemporaneous far-UV and H$\alpha$ observations, would
allow us to investigate the origin of the deficit of
ionizing photons and better constrain the nature of the
hot component. If confirmed, Sgr~S1 could represent
the first known symbiotic binary in the Sagittarius dwarf
spheroidal galaxy \citep[see][]{2026ApJS..285...45M}.

\begin{acknowledgments}
B.A. acknowledges support through the Ram\'on y Cajal grant RYC2022-037011-I, funded by
MICIU/AEI/10.13039/501100011033 and by the European Social Fund Plus (ESF+). Y.P. and S.R.M. acknowledge support from NSF grant AST-2307864. This work uses data from the \textit{Gaia} mission
(\url{https://www.cosmos.esa.int/gaia}) of the European
Space Agency (ESA). The \textit{Gaia} Data Processing and
Analysis Consortium (DPAC,
\url{https://www.cosmos.esa.int/web/gaia/dpac/consortium})
processed these data. DPAC has received funding from national
institutions, particularly those participating in the
\textit{Gaia} Multilateral Agreement. This work uses APOGEE-2S spectra from Data Release~17 of
the Sloan Digital Sky Survey~IV (SDSS-IV,
\url{https://www.sdss4.org/}). The Alfred P. Sloan Foundation,
the Office of Science of the U.S. Department of Energy, and
the Participating Institutions funded SDSS-IV. The University
of Utah's Center for High Performance Computing provided
support and computing resources for SDSS-IV. The Astrophysical Research Consortium manages SDSS-IV on
behalf of the Participating Institutions of the SDSS
Collaboration. These include the Brazilian, Chilean, French,
Korean, and United Kingdom Participation Groups, the Carnegie
Institution for Science, Carnegie Mellon University, the
Center for Astrophysics $\vert$ Harvard \& Smithsonian,
the Instituto de Astrof\'isica de Canarias, The Johns Hopkins
University, the Kavli Institute for the Physics and Mathematics
of the Universe (IPMU) at the University of Tokyo, Lawrence
Berkeley National Laboratory, the Leibniz-Institut f\"ur
Astrophysik Potsdam (AIP), the Max-Planck-Institut f\"ur
Astronomie (MPIA Heidelberg), the Max-Planck-Institut f\"ur
Astrophysik (MPA Garching), the Max-Planck-Institut f\"ur
extraterrestrische Physik (MPE), the National Astronomical
Observatories of China, New Mexico State University, New York
University, the University of Notre Dame, Observat\'orio
Nacional/MCTI, The Ohio State University, Pennsylvania State
University, Shanghai Astronomical Observatory, the Universidad
Nacional Aut\'onoma de M\'exico, the University of Arizona,
the University of Colorado Boulder, the University of Oxford,
the University of Portsmouth, the University of Utah, the
University of Virginia, the University of Washington, the
University of Wisconsin, Vanderbilt University, and Yale
University. This work is based on observations collected at the European
Southern Observatory under ESO programme~385.D-0430(A).
We obtained the reduced FLAMES/GIRAFFE MEDUSA spectra from
the ESO Science Archive Facility
(\url{https://doi.org/10.18727/archive/27}). This work makes use of observations from the Las Cumbres
Observatory global telescope network. The NRES spectra were
obtained with the 1~m telescopes at Sutherland and Cerro
Tololo under program UTX2021B-001. This work uses observations from the Galaxy Evolution
Explorer (GALEX), obtained through the Mikulski Archive
for Space Telescopes (MAST) at the Space Telescope Science
Institute, operated by the Association of Universities
for Research in Astronomy, Inc., under NASA contract
NAS5-26555. We acknowledge the use of data from the Two Micron
All Sky Survey (2MASS), a collaboration between the University
of Massachusetts and the Infrared Processing and Analysis
Center at the California Institute of Technology, supported
by NASA and the National Science Foundation. This work also
uses AllWISE data products from the Wide-field Infrared
Survey Explorer (WISE) and NEOWISE. WISE is a collaboration
between the University of California, Los Angeles, and the
Jet Propulsion Laboratory (JPL) at the California Institute
of Technology. NEOWISE is a JPL project. Both missions were
funded by NASA. The GALEX photometry used in this work is available
through MAST
\dataset[10.17909/T9H59D]{https://doi.org/10.17909/T9H59D}.
The 2MASS and AllWISE photometry is available through
the NASA/IPAC Infrared Science Archive
\dataset[10.26131/IRSA2]{https://doi.org/10.26131/IRSA2}
and
\dataset[10.26131/IRSA1]{https://doi.org/10.26131/IRSA1},
respectively. B.A. used generative AI (OpenAI, GPT-6.3 Astra) to assist
with literature searches and the drafting and editing of
the manuscript. The authors assume full responsibility for
the scientific content of this Letter.
\end{acknowledgments}

\appendix

\section{Radial velocity zero points}\label{app:rv_offsets}

\begin{figure*}[!htbp]
\centering
\includegraphics[width=0.92\textwidth]{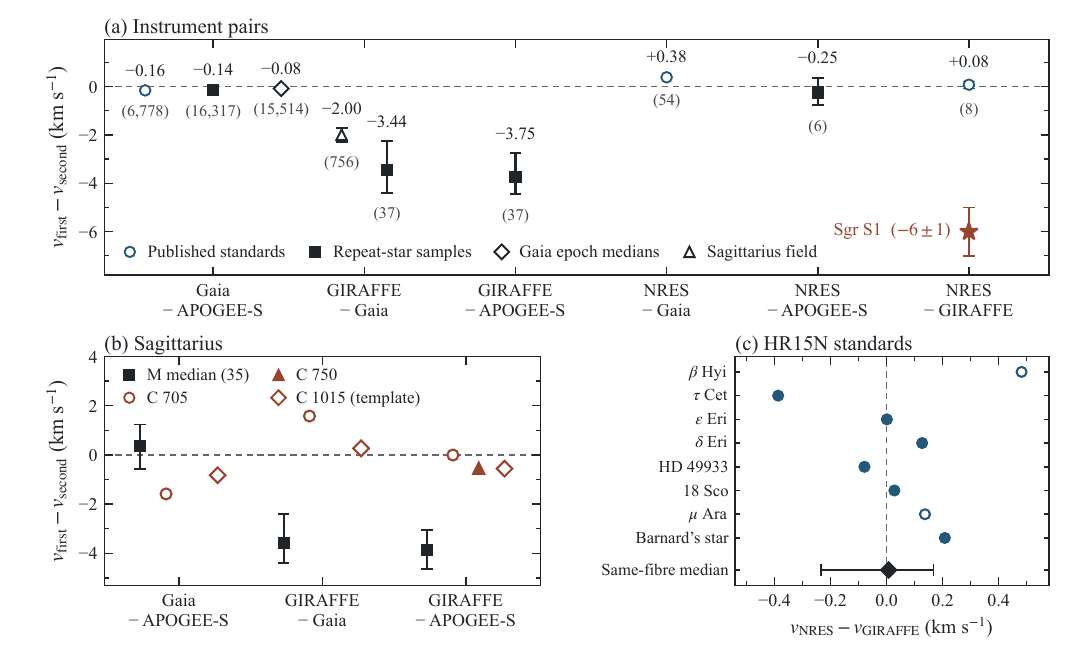}
\caption{(a) Median RV differences (first minus second) for published
standards \citep{2018AJ....156...90H,2023RAA....23k5026L,2018AA616A7Soubiran}
and comparison samples. Parentheses give sample sizes. Bars show 95\%
intervals from 10,000 bootstrap resamples of stars. The open diamond
uses per-star medians of at least three valid Gaia transits. The star
marks Sgr~S1 with its internal uncertainty. (b) Squares show medians
for the 35 Sagittarius M stars. Carbon stars are labelled individually.
Only carbon star~705 meets the APOGEE-S repeat criterion of at least
three nights spanning 30~days or more, with a nightly RV dispersion
$\leq0.50\,\mathrm{km\,s^{-1}}$. (c) NRES minus GIRAFFE HR15N
differences for eight standards. Filled circles mark the six stars
observed through the Sgr~S1 fibre. The diamond gives their same-fibre
median and 95\% bootstrap interval, resampling stars with each star's
exposures kept together.}
\label{fig:rv_offsets}
\end{figure*}

We adopt APOGEE-S DR17 \citep{2022ApJS..259...35A} as the radial
velocity (RV) reference for Sgr~S1. The median Gaia catalogue minus
APOGEE-S difference is $-0.14\,\mathrm{km\,s^{-1}}$ for 16,317 stars
(Figure~\ref{fig:rv_offsets}a). For the Gaia DR4 transits
\citep{Blomme2026RVS}, we use the individual uncertainties and a
zero-centred Gaussian prior of width $2\,\mathrm{km\,s^{-1}}$ on their
common offset. Table~\ref{tab:rv_four} lists six reference stars
observed by all four facilities. In Sagittarius, the median GIRAFFE minus APOGEE-S difference is
$-3.85\,\mathrm{km\,s^{-1}}$ for 35 M stars
(Figure~\ref{fig:rv_offsets}b). For star~1015, the carbon-star
template used for Sgr~S1 by \citet{2012MNRAS.427.2647M}, the GIRAFFE
RV differs from APOGEE-S by $-0.56$ and from Gaia by
$+0.27\,\mathrm{km\,s^{-1}}$. We therefore retain the published 2010
GIRAFFE RV of Sgr~S1, $+135.47\pm2.54\,\mathrm{km\,s^{-1}}$. Its
uncertainty combines the scatter across spectral regions (1.57) and
the absolute template uncertainty ($2.0\,\mathrm{km\,s^{-1}}$) in
quadrature. Cross-correlating five photospheric NRES orders from 2021 with the
2010 GIRAFFE spectra gives
$v_{\rm NRES}-v_{\rm GIRAFFE}=-6\pm1\,\mathrm{km\,s^{-1}}$ for Sgr~S1.
We masked H$\alpha$ emission and estimated the internal uncertainty
by resampling 20~\AA{} intervals. The absolute GIRAFFE uncertainty
cancels in this difference. Six HR15N standards observed through the
same NRES fibre as Sgr~S1 give $+0.01\pm0.09\,\mathrm{km\,s^{-1}}$
(Figure~\ref{fig:rv_offsets}c). We centre the relative zero point on
this median and add an assumed $1\,\mathrm{km\,s^{-1}}$ in quadrature
to its uncertainty for the transfer to HR14B and HR16. 

\begin{deluxetable*}{lrrrrrr}[!htbp]
\tabletypesize{\footnotesize}
\tablecaption{RV reference stars observed by all four facilities\label{tab:rv_four}}
\tablehead{
\multicolumn{3}{c}{} &
\multicolumn{4}{c}{$v\pm u$ ($\mathrm{km\,s^{-1}}$)} \\
\colhead{Star} & \colhead{$N_{\rm ref}$} & \colhead{$T_{\rm ref}$ (yr)} &
\colhead{APOGEE} & \colhead{Gaia} & \colhead{GIRAFFE} & \colhead{NRES}}
\startdata
Fagerholm 153 & 131 & 34.2 & $+33.87\pm0.04$ & $+32.69\pm0.57$ & $+33.43\pm0.48$ & $+34.07\pm0.27$ \\
18 Sco        &  60 &  5.9 & $+12.63\pm0.07$ & $+11.67\pm0.12$ & $+12.13\pm0.14$ & $+12.12\pm0.05$ \\
HD 49933      &  20 & 11.9 & $-11.71\pm0.05$ & $-12.27\pm0.12$ & $-11.50\pm0.20$ & $-11.73\pm0.05$ \\
GJ 205        & 107 & 18.2 &  $+8.20\pm0.03$ &  $+8.23\pm0.12$ &  $+8.04\pm0.35$ &  $+8.47\pm0.02$ \\
GJ 526        &  41 & 15.4 & $+15.51\pm0.18$ & $+15.54\pm0.12$ & $+15.57\pm0.37$ & $+16.02\pm0.18$ \\
HD 122563     & 387 &  1.2 & $-25.52\pm0.09$ & $-26.10\pm0.12$ & $-26.71\pm0.41$ & $-25.71\pm0.21$
\enddata
\tablecomments{Gaia entries are DR4 catalogue RVs. Ground-based
entries are medians of nightly RVs with 68\% internal uncertainties,
including excess night-to-night variance. Fagerholm~153 was observed
with APOGEE-S and GIRAFFE HR18. The other five stars used the northern
APOGEE 1-m feed and GIRAFFE HR15N. $N_{\rm ref}$ and $T_{\rm ref}$
give the number and span of independent measurements for Fagerholm~153
\citep{Geller2015}, HD~122563 \citep{Creevey2019}, and the other four
stars \citep{2018AA616A7Soubiran}.}
\end{deluxetable*}

% Bibliografía: añade tus entradas a references.bib, cita con \citep{clave}
% o \citet{clave} y descomenta la línea \bibliography cuando haya una cita.
\bibliographystyle{aasjournalv7.1}
\bibliography{references}

@article{2017AJ....154...94M,
  author = {{Majewski}, Steven R. and {Schiavon}, Ricardo P. and {Frinchaboy}, Peter M. and
            {Allende Prieto}, Carlos and {Barkhouser}, Robert and {Bizyaev}, Dmitry and
            {Blank}, Basil and {Brunner}, Sophia and {Burton}, Adam and {Carrera}, Ricardo and
            {Chojnowski}, S. Drew and {Cunha}, K{\'a}tia and {Epstein}, Courtney and
            {Fitzgerald}, Greg and {Garc{\'\i}a P{\'e}rez}, Ana E. and {Hearty}, Fred R. and
            {Henderson}, Chuck and {Holtzman}, Jon A. and {Johnson}, Jennifer A. and
            {Lam}, Charles R. and {Lawler}, James E. and {Maseman}, Paul and
            {M{\'e}sz{\'a}ros}, Szabolcs and {Nelson}, Matthew and {Nguyen}, Duy Coung and
            {Nidever}, David L. and {Pinsonneault}, Marc and {Shetrone}, Matthew and
            {Smee}, Stephen and {Smith}, Verne V. and {Stolberg}, Todd and
            {Skrutskie}, Michael F. and {Walker}, Eric and {Wilson}, John C. and
            {Zasowski}, Gail and {Anders}, Friedrich and {Basu}, Sarbani and
            {Beland}, Stephane and {Blanton}, Michael R. and {Bovy}, Jo and
            {Brownstein}, Joel R. and {Carlberg}, Joleen and {Chaplin}, William and
            {Chiappini}, Cristina and {Eisenstein}, Daniel J. and {Elsworth}, Yvonne and
            {Feuillet}, Diane and {Fleming}, Scott W. and {Galbraith-Frew}, Jessica and
            {Garc{\'\i}a}, Rafael A. and {Garc{\'\i}a-Hern{\'a}ndez}, D. An{\'\i}bal and
            {Gillespie}, Bruce A. and {Girardi}, L{\'e}o and {Gunn}, James E. and
            {Hasselquist}, Sten and {Hayden}, Michael R. and {Hekker}, Saskia and
            {Ivans}, Inese and {Kinemuchi}, Karen and {Klaene}, Mark and {Mahadevan}, Suvrath and
            {Mathur}, Savita and {Mosser}, Beno{\^\i}t and {Muna}, Demitri and
            {Munn}, Jeffrey A. and {Nichol}, Robert C. and {O'Connell}, Robert W. and
            {Parejko}, John K. and {Robin}, A. C. and {Rocha-Pinto}, Helio and
            {Schultheis}, Matthias and {Serenelli}, Aldo M. and {Shane}, Neville and
            {Silva Aguirre}, Victor and {Sobeck}, Jennifer S. and {Thompson}, Benjamin and
            {Troup}, Nicholas W. and {Weinberg}, David H. and {Zamora}, Olga},
  title = {{The Apache Point Observatory Galactic Evolution Experiment (APOGEE)}},
  journal = {AJ},
  year = {2017},
  volume = {154},
  pages = {94},
  doi = {10.3847/1538-3881/aa784d}
}

@article{2012MNRAS.427.2647M,
  author = {{McDonald}, Iain and {White}, Jennifer R. and {Zijlstra}, Albert A. and
            {Guzman Ramirez}, Lizette and {Szyszka}, Cezary and {van Loon}, Jacobus Th. and
            {Lagadec}, Eric and {Jones}, Olivia C.},
  title = {{Carbon enrichment of the evolved stars in the Sagittarius dwarf spheroidal}},
  journal = {MNRAS},
  year = {2012},
  volume = {427},
  pages = {2647--2659},
  doi = {10.1111/j.1365-2966.2012.22109.x}
}

@article{2020ApJ...889...63H,
  author = {{Hayes}, Christian R. and {Majewski}, Steven R. and {Hasselquist}, Sten and
            {Anguiano}, Borja and {Shetrone}, Matthew and {Law}, David R. and
            {Schiavon}, Ricardo P. and {Cunha}, Katia and {Smith}, Verne V. and
            {Beaton}, Rachael L. and {Price-Whelan}, Adrian M. and {Allende Prieto}, Carlos and
            {Battaglia}, Giuseppina and {Bizyaev}, Dmitry and {Brownstein}, Joel R. and
            {Cohen}, Roger E. and {Frinchaboy}, Peter M. and
            {Garc{\'\i}a-Hern{\'a}ndez}, D. A. and {Lacerna}, Ivan and {Lane}, Richard R. and
            {M{\'e}sz{\'a}ros}, Szabolcs and {Moni Bidin}, Christian and
            {Mu{\~n}oz}, Ricardo R. and {Nidever}, David L. and {Oravetz}, Audrey and
            {Oravetz}, Daniel and {Pan}, Kaike and {Roman-Lopes}, Alexandre and
            {Sobeck}, Jennifer and {Stringfellow}, Guy},
  title = {{Metallicity and $\alpha$-Element Abundance Gradients along the Sagittarius Stream as Seen by APOGEE}},
  journal = {ApJ},
  year = {2020},
  volume = {889},
  pages = {63},
  doi = {10.3847/1538-4357/ab62ad}
}

@article{2021AJ....162..303S,
  author = {{Santana}, Felipe A. and {Beaton}, Rachael L. and {Covey}, Kevin R. and
            {O'Connell}, Julia E. and {Longa-Pe{\~n}a}, Pen{\'e}lope and {Cohen}, Roger and
            {Fern{\'a}ndez-Trincado}, Jos{\'e} G. and {Hayes}, Christian R. and
            {Zasowski}, Gail and {Sobeck}, Jennifer S. and {Majewski}, Steven R. and
            {Chojnowski}, S. D. and {De Lee}, Nathan and {Oelkers}, Ryan J. and
            {Stringfellow}, Guy S. and {Almeida}, Andr{\'e}s and {Anguiano}, Borja and
            {Donor}, John and {Frinchaboy}, Peter M. and {Hasselquist}, Sten and
            {Johnson}, Jennifer A. and {Kollmeier}, Juna A. and {Nidever}, David L. and
            {Price-Whelan}, Adrian M. and {Rojas-Arriagada}, Alvaro and {Schultheis}, Mathias and
            {Shetrone}, Matthew and {Simon}, Joshua D. and {Aerts}, Conny and
            {Borissova}, Jura and {Drout}, Maria R. and {Geisler}, Doug and {Law}, C. Y. and
            {Medina}, Nicolas and {Minniti}, Dante and {Monachesi}, Antonela and
            {Mu{\~n}oz}, Ricardo R. and {Poleski}, Rados{\l}aw and {Roman-Lopes}, Alexandre and
            {Schlaufman}, Kevin C. and {Stutz}, Amelia M. and {Teske}, Johanna and
            {Tkachenko}, Andrew and {Van Saders}, Jennifer L. and {Weinberger}, Alycia J. and
            {Zoccali}, Manuela},
  title = {{Final Targeting Strategy for the SDSS-IV APOGEE-2S Survey}},
  journal = {AJ},
  year = {2021},
  volume = {162},
  pages = {303},
  doi = {10.3847/1538-3881/ac2cbc}
}

@article{2019PASP..131e5001W,
  author = {{Wilson}, J. C. and {Hearty}, F. R. and {Skrutskie}, M. F. and {Majewski}, S. R. and
            {Holtzman}, J. A. and {Eisenstein}, D. and {Gunn}, J. and {Blank}, B. and
            {Henderson}, C. and {Smee}, S. and {Nelson}, M. and {Nidever}, D. and {Arns}, J. and
            {Barkhouser}, R. and {Barr}, J. and {Beland}, S. and {Bershady}, M. A. and
            {Blanton}, M. R. and {Brunner}, S. and {Burton}, A. and {Carey}, L. and
            {Carr}, M. and {Colque}, J. P. and {Crane}, J. and {Damke}, G. J. and
            {Davidson}, Jr., J. W. and {Dean}, J. and {Di Mille}, F. and {Don}, K. W. and
            {Ebelke}, G. and {Evans}, M. and {Fitzgerald}, G. and {Gillespie}, B. and
            {Hall}, M. and {Harding}, A. and {Harding}, P. and {Hammond}, R. and
            {Hancock}, D. and {Harrison}, C. and {Hope}, S. and {Horne}, T. and {Karakla}, J. and
            {Lam}, C. and {Leger}, F. and {MacDonald}, N. and {Maseman}, P. and
            {Matsunari}, J. and {Melton}, S. and {Mitcheltree}, T. and {O'Brien}, T. and
            {O'Connell}, R. W. and {Patten}, A. and {Richardson}, W. and {Rieke}, G. and
            {Rieke}, M. and {Roman-Lopes}, A. and {Schiavon}, R. P. and {Sobeck}, J. S. and
            {Stolberg}, T. and {Stoll}, R. and {Tembe}, M. and {Trujillo}, J. D. and
            {Uomoto}, A. and {Vernieri}, M. and {Walker}, E. and {Weinberg}, D. H. and
            {Young}, E. and {Anthony-Brumfield}, B. and {Bizyaev}, D. and {Breslauer}, B. and
            {De Lee}, N. and {Downey}, J. and {Halverson}, S. and {Huehnerhoff}, J. and
            {Klaene}, M. and {Leon}, E. and {Long}, D. and {Mahadevan}, S. and
            {Malanushenko}, E. and {Nguyen}, D. C. and {Owen}, R. and
            {S{\'a}nchez-Gallego}, J. R. and {Sayres}, C. and {Shane}, N. and
            {Shectman}, S. A. and {Shetrone}, M. and {Skinner}, D. and {Stauffer}, F. and
            {Zhao}, B.},
  title = {{The Apache Point Observatory Galactic Evolution Experiment (APOGEE) Spectrographs}},
  journal = {PASP},
  year = {2019},
  volume = {131},
  pages = {055001},
  doi = {10.1088/1538-3873/ab0075}
}

@article{2022ApJS..259...35A,
  author = {{Abdurro'uf} and {Accetta}, Katherine and {Aerts}, Conny and
            {Silva Aguirre}, V{\'\i}ctor and {Ahumada}, Romina and {Ajgaonkar}, Nikhil and
            {Filiz Ak}, N. and {Alam}, Shadab and {Allende Prieto}, Carlos and
            {Almeida}, Andr{\'e}s and {Anders}, Friedrich and {Anderson}, Scott F. and
            {Andrews}, Brett H. and {Anguiano}, Borja and {Aquino-Ort{\'\i}z}, Erik and
            {Arag{\'o}n-Salamanca}, Alfonso and {Argudo-Fern{\'a}ndez}, Maria and
            {Ata}, Metin and {Aubert}, Marie and {Avila-Reese}, Vladimir and
            {Badenes}, Carles and {Barb{\'a}}, Rodolfo H. and {Barger}, Kat and
            {Barrera-Ballesteros}, Jorge K. and {Beaton}, Rachael L. and {Beers}, Timothy C. and
            {Belfiore}, Francesco and {Bender}, Chad F. and {Bernardi}, Mariangela and
            {Bershady}, Matthew A. and {Beutler}, Florian and {Moni Bidin}, Christian and
            {Bird}, Jonathan C. and {Bizyaev}, Dmitry and {Blanc}, Guillermo A. and
            {Blanton}, Michael R. and {Boardman}, Nicholas Fraser and {Bolton}, Adam S. and
            {Boquien}, M{\'e}d{\'e}ric and {Borissova}, Jura and {Bovy}, Jo and
            {Brandt}, W. N. and {Brown}, Jordan and {Brownstein}, Joel R. and
            {Brusa}, Marcella and {Buchner}, Johannes and {Bundy}, Kevin and
            {Burchett}, Joseph N. and {Bureau}, Martin and {Burgasser}, Adam and
            {Cabang}, Tuesday K. and {Campbell}, Stephanie and {Cappellari}, Michele and
            {Carlberg}, Joleen K. and {Wanderley}, F{\'a}bio Carneiro and {Carrera}, Ricardo and
            {Cash}, Jennifer and {Chen}, Yan-Ping and {Chen}, Wei-Huai and {Cherinka}, Brian and
            {Chiappini}, Cristina and {Choi}, Peter Doohyun and {Chojnowski}, S. Drew and
            {Chung}, Haeun and {Clerc}, Nicolas and {Cohen}, Roger E. and
            {Comerford}, Julia M. and {Comparat}, Johan and {da Costa}, Luiz and
            {Covey}, Kevin and {Crane}, Jeffrey D. and {Cruz-Gonzalez}, Irene and
            {Culhane}, Connor and {Cunha}, Katia and {Dai}, Y. Sophia and {Damke}, Guillermo and
            {Darling}, Jeremy and {Davidson}, Jr., James W. and {Davies}, Roger and
            {Dawson}, Kyle and {De Lee}, Nathan and {Diamond-Stanic}, Aleksandar M. and
            {Cano-D{\'\i}az}, Mariana and {S{\'a}nchez}, Helena Dom{\'\i}nguez and
            {Donor}, John and {Duckworth}, Chris and {Dwelly}, Tom and
            {Eisenstein}, Daniel J. and {Elsworth}, Yvonne P. and {Emsellem}, Eric and
            {Eracleous}, Mike and {Escoffier}, Stephanie and {Fan}, Xiaohui and {Farr}, Emily and
            {Feng}, Shuai and {Fern{\'a}ndez-Trincado}, Jos{\'e} G. and {Feuillet}, Diane and
            {Filipp}, Andreas and {Fillingham}, Sean P. and {Frinchaboy}, Peter M. and
            {Fromenteau}, Sebastien and {Galbany}, Llu{\'\i}s and {Garc{\'\i}a}, Rafael A. and
            {Garc{\'\i}a-Hern{\'a}ndez}, D. A. and {Ge}, Junqiang and {Geisler}, Doug and
            {Gelfand}, Joseph and {G{\'e}ron}, Tobias and {Gibson}, Benjamin J. and
            {Goddy}, Julian and {Godoy-Rivera}, Diego and {Grabowski}, Kathleen and
            {Green}, Paul J. and {Greener}, Michael and {Grier}, Catherine J. and
            {Griffith}, Emily and {Guo}, Hong and {Guy}, Julien and {Hadjara}, Massinissa and
            {Harding}, Paul and {Hasselquist}, Sten and {Hayes}, Christian R. and
            {Hearty}, Fred and {Hern{\'a}ndez}, Jes{\'u}s and {Hill}, Lewis and
            {Hogg}, David W. and {Holtzman}, Jon A. and {Horta}, Danny and {Hsieh}, Bau-Ching and
            {Hsu}, Chin-Hao and {Hsu}, Yun-Hsin and {Huber}, Daniel and
            {Huertas-Company}, Marc and {Hutchinson}, Brian and {Hwang}, Ho Seong and
            {Ibarra-Medel}, H{\'e}ctor J. and {Chitham}, Jacob Ider and {Ilha}, Gabriele S. and
            {Imig}, Julie and {Jaekle}, Will and {Jayasinghe}, Tharindu and {Ji}, Xihan and
            {Johnson}, Jennifer A. and {Jones}, Amy and {J{\"o}nsson}, Henrik and
            {Katkov}, Ivan and {Khalatyan}, Arman and {Kinemuchi}, Karen and {Kisku}, Shobhit and
            {Knapen}, Johan H. and {Kneib}, Jean-Paul and {Kollmeier}, Juna A. and
            {Kong}, Miranda and {Kounkel}, Marina and {Kreckel}, Kathryn and
            {Krishnarao}, Dhanesh and {Lacerna}, Ivan and {Lane}, Richard R. and
            {Langgin}, Rachel and {Lavender}, Ramon and {Law}, David R. and {Lazarz}, Daniel and
            {Leung}, Henry W. and {Leung}, Ho-Hin and {Lewis}, Hannah M. and {Li}, Cheng and
            {Li}, Ran and {Lian}, Jianhui and {Liang}, Fu-Heng and {Lin}, Lihwai and
            {Lin}, Yen-Ting and {Lin}, Sicheng and {Lintott}, Chris and {Long}, Dan and
            {Longa-Pe{\~n}a}, Pen{\'e}lope and {L{\'o}pez-Cob{\'a}}, Carlos and
            {Lu}, Shengdong and {Lundgren}, Britt F. and {Luo}, Yuanze and
            {Mackereth}, J. Ted and {de la Macorra}, Axel and {Mahadevan}, Suvrath and
            {Majewski}, Steven R. and {Manchado}, Arturo and {Mandeville}, Travis and
            {Maraston}, Claudia and {Margalef-Bentabol}, Berta and {Masseron}, Thomas and
            {Masters}, Karen L. and {Mathur}, Savita and {McDermid}, Richard M. and
            {Mckay}, Myles and {Merloni}, Andrea and {Merrifield}, Michael and
            {Meszaros}, Szabolcs and {Miglio}, Andrea and {Di Mille}, Francesco and
            {Minniti}, Dante and {Minsley}, Rebecca and {Monachesi}, Antonela and
            {Moon}, Jeongin and {Mosser}, Benoit and {Mulchaey}, John and {Muna}, Demitri and
            {Mu{\~n}oz}, Ricardo R. and {Myers}, Adam D. and {Myers}, Natalie and
            {Nadathur}, Seshadri and {Nair}, Preethi and {Nandra}, Kirpal and
            {Neumann}, Justus and {Newman}, Jeffrey A. and {Nidever}, David L. and
            {Nikakhtar}, Farnik and {Nitschelm}, Christian and {O'Connell}, Julia E. and
            {Garma-Oehmichen}, Luis and {Luan Souza de Oliveira}, Gabriel and
            {Olney}, Richard and {Oravetz}, Daniel and {Ortigoza-Urdaneta}, Mario and
            {Osorio}, Yeisson and {Otter}, Justin and {Pace}, Zachary J. and
            {Padilla}, Nelson and {Pan}, Kaike and {Pan}, Hsi-An and {Parikh}, Taniya and
            {Parker}, James and {Peirani}, Sebastien and {Pe{\~n}a Ram{\'\i}rez}, Karla and
            {Penny}, Samantha and {Percival}, Will J. and {Perez-Fournon}, Ismael and
            {Pinsonneault}, Marc and {Poidevin}, Fr{\'e}d{\'e}rick and
            {Poovelil}, Vijith Jacob and {Price-Whelan}, Adrian M. and
            {B{\'a}rbara de Andrade Queiroz}, Anna and {Raddick}, M. Jordan and {Ray}, Amy and
            {Rembold}, Sandro Barboza and {Riddle}, Nicole and {Riffel}, Rogemar A. and
            {Riffel}, Rog{\'e}rio and {Rix}, Hans-Walter and {Robin}, Annie C. and
            {Rodr{\'\i}guez-Puebla}, Aldo and {Roman-Lopes}, Alexandre and
            {Rom{\'a}n-Z{\'u}{\~n}iga}, Carlos and {Rose}, Benjamin and {Ross}, Ashley J. and
            {Rossi}, Graziano and {Rubin}, Kate H. R. and {Salvato}, Mara and
            {S{\'a}nchez}, Seb{\'a}stian F. and {S{\'a}nchez-Gallego}, Jos{\'e} R. and
            {Sanderson}, Robyn and {Santana Rojas}, Felipe Antonio and {Sarceno}, Edgar and
            {Sarmiento}, Regina and {Sayres}, Conor and {Sazonova}, Elizaveta and
            {Schaefer}, Adam L. and {Schiavon}, Ricardo and {Schlegel}, David J. and
            {Schneider}, Donald P. and {Schultheis}, Mathias and {Schwope}, Axel and
            {Serenelli}, Aldo and {Serna}, Javier and {Shao}, Zhengyi and {Shapiro}, Griffin and
            {Sharma}, Anubhav and {Shen}, Yue and {Shetrone}, Matthew and {Shu}, Yiping and
            {Simon}, Joshua D. and {Skrutskie}, M. F. and {Smethurst}, Rebecca and
            {Smith}, Verne and {Sobeck}, Jennifer and {Spoo}, Taylor and {Sprague}, Dani and
            {Stark}, David V. and {Stassun}, Keivan G. and {Steinmetz}, Matthias and
            {Stello}, Dennis and {Stone-Martinez}, Alexander and {Storchi-Bergmann}, Thaisa and
            {Stringfellow}, Guy S. and {Stutz}, Amelia and {Su}, Yung-Chau and
            {Taghizadeh-Popp}, Manuchehr and {Talbot}, Michael S. and {Tayar}, Jamie and
            {Telles}, Eduardo and {Teske}, Johanna and {Thakar}, Ani and
            {Theissen}, Christopher and {Tkachenko}, Andrew and {Thomas}, Daniel and
            {Tojeiro}, Rita and {Hernandez Toledo}, Hector and {Troup}, Nicholas W. and
            {Trump}, Jonathan R. and {Trussler}, James and {Turner}, Jacqueline and
            {Tuttle}, Sarah and {Unda-Sanzana}, Eduardo and
            {V{\'a}zquez-Mata}, Jos{\'e} Antonio and {Valentini}, Marica and
            {Valenzuela}, Octavio and {Vargas-Gonz{\'a}lez}, Jaime and
            {Vargas-Maga{\~n}a}, Mariana and {Alfaro}, Pablo Vera and {Villanova}, Sandro and
            {Vincenzo}, Fiorenzo and {Wake}, David and {Warfield}, Jack T. and
            {Washington}, Jessica Diane and {Weaver}, Benjamin Alan and
            {Weijmans}, Anne-Marie and {Weinberg}, David H. and {Weiss}, Achim and
            {Westfall}, Kyle B. and {Wild}, Vivienne and {Wilde}, Matthew C. and
            {Wilson}, John C. and {Wilson}, Robert F. and {Wilson}, Mikayla and
            {Wolf}, Julien and {Wood-Vasey}, W. M. and {Yan}, Renbin and {Zamora}, Olga and
            {Zasowski}, Gail and {Zhang}, Kai and {Zhao}, Cheng and {Zheng}, Zheng and
            {Zheng}, Zheng and {Zhu}, Kai},
  title = {{The Seventeenth Data Release of the Sloan Digital Sky Surveys: Complete Release of MaNGA, MaStar, and APOGEE-2 Data}},
  journal = {ApJS},
  year = {2022},
  volume = {259},
  pages = {35},
  doi = {10.3847/1538-4365/ac4414}
}

@article{GaiaDR4,
  author = {{Gaia Collaboration} and Brown, A. G. A. and Vallenari, A. and
            Sahlmann, J. and de Bruijne, J. H. J. and others},
  title = {{Gaia} Data Release 4. Content and Properties},
  journal = {A\&A}, year = {2026}, note = {in press},
  archivePrefix = {arXiv}, eprint = {2612.06191}
}

@article{Blomme2026RVS,
  author = {Blomme, R. and Fr{\'e}mat, Y. and Marchal, O. and
            Sartoretti, P. and Guerrier, A. and others},
  title = {{Gaia} Data Release 4: Epoch {Radial Velocity Spectrometer}
           spectra and radial velocities},
  journal = {A\&A}, year = {2026}, note = {in press},
  archivePrefix = {arXiv}, eprint = {2612.04042}
}

@article{Hernandez2026Astrometry,
  author = {Hern{\'a}ndez, J. and Lindegren, L. and Klioner, S. and
            Bastian, U. and Bombrun, A. and others},
  title = {{Gaia} Data Release 4: The astrometric solution},
  journal = {A\&A}, year = {2026}, note = {in press},
  archivePrefix = {arXiv}, eprint = {2612.03167}
}

@article{Montegriffo2026XP,
  author = {Montegriffo, P. and {De Angeli}, F. and Andrae, R. and
            Bellazzini, M. and Delchambre, L. and others},
  title = {{Gaia} Data Release 4: External calibration of {BP/RP}
           low-resolution spectroscopic data},
  journal = {arXiv e-prints}, year = {2026},
  archivePrefix = {arXiv}, eprint = {2612.03817}
}

@article{2021MNRAS.501.2279V,
  author  = {{Vasiliev}, Eugene and {Belokurov}, Vasily and {Erkal}, Denis},
  title   = {Tango for three: {Sagittarius}, {LMC}, and the {Milky Way}},
  journal = {MNRAS},
  year    = {2021},
  volume  = {501},
  number  = {2},
  pages   = {2279--2304},
  doi     = {10.1093/mnras/staa3673}
}

@article{2002Msngr.110....1P,
  author  = {Pasquini, L. and Avila, G. and Blecha, A. and
             Cacciari, C. and Cayatte, V. and Colless, M. and
             Damiani, F. and de Propris, R. and Dekker, H. and
             di Marcantonio, P. and Farrell, T. and Gillingham, P. and
             Guinouard, I. and Hammer, F. and Kaufer, A. and Hill, V. and
             Marteaud, M. and Modigliani, A. and Mulas, G. and North, P. and
             Popovic, D. and Rossetti, E. and Royer, F. and Santin, P. and
             Schmutzer, R. and Simond, G. and Vola, P. and Waller, L. and
             Zoccali, M.},
  title   = {Installation and Commissioning of {FLAMES}, the {VLT} Multifibre Facility},
  journal = {The Messenger},
  year    = {2002},
  volume  = {110},
  pages   = {1--9},
  url     = {https://www.eso.org/sci/publications/messenger/archive/no.110-dec02/messenger-no110-1-9.pdf}
}

@article{2018AJ....156...90H,
  author  = {Huang, Y. and Liu, X.-W. and Chen, B.-Q. and
             Zhang, H.-W. and Yuan, H.-B. and Xiang, M.-S. and
             Wang, C. and Tian, Z.-J.},
  title   = {A New Catalog of Radial Velocity Standard Stars
             from the {APOGEE} Data},
  journal = {\aj},
  year    = {2018},
  volume  = {156},
  pages   = {90},
  doi     = {10.3847/1538-3881/aacda5}
}

@article{2023RAA....23k5026L,
  author  = {Li, Qing-Zheng and Huang, Yang and Dong, Xiao-Bo and
             Chen, Jian-Jun and Luo, A-Li},
  title   = {An Update of the Catalog of Radial Velocity Standard
             Stars from the {APOGEE DR17}},
  journal = {Research in Astronomy and Astrophysics},
  year    = {2023},
  volume  = {23},
  pages   = {115026},
  doi     = {10.1088/1674-4527/acf1e5}
}

@article{2018AA616A7Soubiran,
  author  = {Soubiran, C. and Jasniewicz, G. and Chemin, L. and
             Zurbach, C. and Brouillet, N. and others},
  title   = {{Gaia} Data Release 2: The catalogue of radial
             velocity standard stars},
  journal = {\aap},
  year    = {2018},
  volume  = {616},
  pages   = {A7},
  doi     = {10.1051/0004-6361/201832795}
}

@article{Geller2015,
  author  = {Geller, A. M. and Latham, D. W. and Mathieu, R. D.},
  title   = {Stellar Radial Velocities in the Old Open Cluster
             {M67} ({NGC 2682}). {I}. Memberships, Binaries,
             and Kinematics},
  journal = {\aj},
  year    = {2015},
  volume  = {150},
  pages   = {97},
  doi     = {10.1088/0004-6256/150/3/97}
}

@article{Creevey2019,
  author  = {Creevey, O. and Grundahl, F. and Th{\'e}venin, F. and
             Corsaro, E. and Pall{\'e}, P. L. and Salabert, D. and
             Pichon, B. and Collet, R. and Bigot, L. and
             Antoci, V. and Andersen, M. F.},
  title   = {First detection of oscillations in the Halo giant
             {HD 122563}: Validation of seismic scaling relations
             and new parameters},
  journal = {\aap},
  year    = {2019},
  volume  = {625},
  pages   = {A33},
  doi     = {10.1051/0004-6361/201834721}
}

@article{2013PASP..125.1031B,
  author = {Brown, T. M. and Baliber, N. and Bianco, F. B. and
            Bowman, M. and Burleson, B. and Conway, P. and
            Crellin, M. and Depagne, {\'E}. and {De Vera}, J. and
            Dilday, B. and Dragomir, D. and Dubberley, M. and
            Eastman, J. D. and Elphick, M. and Falarski, M. and
            Foale, S. and Ford, M. and Fulton, B. J. and
            Garza, J. and Gomez, E. L. and Graham, M. and
            Greene, R. and Haldeman, B. and Hawkins, E. and
            Haworth, B. and Haynes, R. and Hidas, M. and
            Hjelstrom, A. E. and Howell, D. A. and Hygelund, J. and
            Lister, T. A. and Lobdill, R. and Martinez, J. and
            Mullins, D. S. and Norbury, M. and Parrent, J. and
            Paulson, R. and Petry, D. L. and Pickles, A. and
            Posner, V. and Rosing, W. E. and Ross, R. and
            Sand, D. J. and Saunders, E. S. and Shobbrook, J. and
            Shporer, A. and Street, R. A. and Thomas, D. and
            Tsapras, Y. and Tufts, J. R. and Valenti, S. and
            {Vander Horst}, K. and Walker, Z. and White, G. and Willis, M.},
  title   = {{Las Cumbres Observatory Global Telescope Network}},
  journal = {PASP},
  year    = {2013},
  volume  = {125},
  pages   = {1031--1055},
  doi     = {10.1086/673168}
}

@inproceedings{2018SPIE10702E..6CS,
  author    = {Siverd, R. J. and Brown, T. M. and Barnes, S. and
               Bowman, M. K. and {De Vera}, J. and Foale, S. and
               Harbeck, D.-R. and Henderson, T. and Hygelund, J. and
               Kirby, A. and McCully, C. and Nation, J. S. and
               Smith, C. and Taylor, B. and Tufts, J. R.},
  title     = {{NRES}: the network of robotic echelle spectrographs},
  booktitle = {{Ground-based and Airborne Instrumentation for Astronomy VII}},
  editor    = {Evans, C. J. and Simard, L. and Takami, H.},
  series    = {Proceedings of SPIE},
  year      = {2018},
  volume    = {10702},
  pages     = {107026C},
  doi       = {10.1117/12.2312800}
}

@article{2007ApJS..173..682M,
  author = {Morrissey, P. and Conrow, T. and Barlow, T. A. and
            Small, T. and Seibert, M. and others},
  title = {The Calibration and Data Products of {GALEX}},
  journal = {\apjs}, year = {2007}, volume = {173}, pages = {682--697},
  doi = {10.1086/520512}
}

@article{2006AJ....131.1163S,
  author = {Skrutskie, M. F. and Cutri, R. M. and Stiening, R. and
            Weinberg, M. D. and Schneider, S. and others},
  title = {The Two Micron All Sky Survey ({2MASS})},
  journal = {\aj}, year = {2006}, volume = {131}, pages = {1163--1183},
  doi = {10.1086/498708}
}

@techreport{2013wise.rept....1C,
  author = {Cutri, R. M. and Wright, E. L. and Conrow, T. and
            Fowler, J. W. and Eisenhardt, P. R. M. and others},
  title = {Explanatory Supplement to the {AllWISE} Data Release Products},
  institution = {Infrared Processing and Analysis Center,
                 California Institute of Technology},
  year = {2013},
  url = {https://irsa.ipac.caltech.edu/data/WISE/docs/release/AllWISE/expsup/}
}

@article{2025ApJS..280...15W,
  author = {Wang, T. and Yuan, H. and Chen, B. and Xiang, M. and
            Zhang, R. and Huang, B. and Gu, H. and Wang, S. and Li, J.},
  title = {An All-sky {3D} Dust Map Based on {Gaia} and {LAMOST}},
  journal = {\apjs}, year = {2025}, volume = {280}, pages = {15},
  doi = {10.3847/1538-4365/adea39}
}

@article{2023ApJ...950...86G,
  author = {Gordon, K. D. and Clayton, G. C. and Decleir, M. and
            Fitzpatrick, E. L. and Massa, D. and Misselt, K. A. and
            Tollerud, E. J.},
  title = {One Relation for All Wavelengths: The Far-ultraviolet to
           Mid-infrared Milky Way Spectroscopic {$R(V)$}-dependent
           Dust Extinction Relationship},
  journal = {\apj}, year = {2023}, volume = {950}, pages = {86},
  doi = {10.3847/1538-4357/accb59}
}

@article{2024A&A...688A.197M,
  author = {M{\'e}sz{\'a}ros, Szabolcs and Bohlin, Ralph and
            {Allende Prieto}, Carlos and Cseh, Borb{\'a}la and
            Kov{\'a}cs, J{\'o}zsef and others},
  title = {The updated {BOSZ} synthetic stellar spectral library},
  journal = {\aap}, year = {2024}, volume = {688}, pages = {A197},
  doi = {10.1051/0004-6361/202449306}
}

@inproceedings{2003IAUS..210P.A20C,
  author = {Castelli, F. and Kurucz, R. L.},
  title = {New Grids of {ATLAS9} Model Atmospheres},
  booktitle = {Modelling of Stellar Atmospheres},
  editor = {Piskunov, N. and Weiss, W. W. and Gray, D. F.},
  series = {IAU Symposium}, volume = {210}, pages = {A20}, year = {2003},
  archivePrefix = {arXiv}, eprint = {astro-ph/0405087}
}

@article{PriceWhelan2026harv,
  author        = {Price-Whelan, Adrian M.},
  title         = {{harv}: Fast orbit sampling for binary stars, exoplanets,
                   and compact object companions with radial velocities
                   and {Gaia} epoch astrometry},
  journal       = {arXiv e-prints},
  year          = {2026},
  pages         = {arXiv:2611.35085},
  eprint        = {2611.35085},
  archivePrefix = {arXiv},
  primaryClass  = {astro-ph.IM},
  doi           = {10.48550/arXiv.2611.35085}
}

@article{2023A&A...673A.155Q,
  author  = {Queiroz, A. B. A. and Anders, F. and Chiappini, C. and
             Khalatyan, A. and Santiago, B. X. and Nepal, S. and
             Steinmetz, M. and Gallart, C. and Valentini, M. and
             {Dal Ponte}, M. and Barbuy, B. and P{\'e}rez-Villegas, A. and
             Masseron, T. and Fern{\'a}ndez-Trincado, J. G. and
             Khoperskov, S. and Minchev, I. and Fern{\'a}ndez-Alvar, E. and
             Lane, R. R. and Nitschelm, C.},
  title   = {{StarHorse} results for spectroscopic surveys and {Gaia DR3}:
             Chrono-chemical populations in the solar vicinity, the genuine
             thick disk, and young alpha-rich stars},
  journal = {A\&A},
  year    = {2023},
  volume  = {673},
  pages   = {A155},
  doi     = {10.1051/0004-6361/202245399}
}

@article{2020ApJ...900L..43L,
  author  = {Lewis, H. M. and Anguiano, B. and Stassun, K. G. and
             Majewski, S. R. and Arras, P. and Sarazin, C. L. and
             Li, Z.-Y. and {De Lee}, N. and Troup, N. W. and
             {Allende Prieto}, C. and Badenes, C. and Cunha, K. and
             Garc{\'i}a-Hern{\'a}ndez, D. A. and Nidever, D. L. and
             Palicio, P. A. and Simon, J. D. and Smith, V. V.},
  title   = {Geometry of the {Draco C1} Symbiotic Binary},
  journal = {ApJL},
  year    = {2020},
  volume  = {900},
  pages   = {L43},
  doi     = {10.3847/2041-8213/abb248}
}

@article{1994MNRAS.269....1R,
  author = {{Robinson}, K. and {Bode}, M. F. and
            {Skopal}, A. and {Ivison}, R. J. and {Meaburn}, J.},
  title = {{On the nature of the emission-line profiles of
            symbiotic stars -- I. Accretion discs}},
  journal = {MNRAS},
  year = {1994},
  volume = {269},
  number = {1},
  pages = {1--12},
  doi = {10.1093/mnras/269.1.1}
}

@article{1997A&A...319..166S,
  author = {{Schwank}, M. and {Schmutz}, W. and
            {Nussbaumer}, H.},
  title = {{Irradiated red giant atmospheres in
            S-type symbiotic stars}},
  journal = {A\&A},
  year = {1997},
  volume = {319},
  pages = {166--175},
  adsurl = {https://ui.adsabs.harvard.edu/abs/1997A&A...319..166S}
}

@article{2000A&AS..146..407B,
  author = {{Belczy{\'n}ski}, K. and
            {Miko{\l}ajewska}, J. and
            {Munari}, U. and {Ivison}, R. J. and
            {Friedjung}, M.},
  title = {{A catalogue of symbiotic stars}},
  journal = {A\&AS},
  year = {2000},
  volume = {146},
  number = {3},
  pages = {407--435},
  doi = {10.1051/aas:2000280}
}

@ARTICLE{1938ApJ....88...52B,
    author = {{Baker}, James G. and {Menzel}, Donald H.},
    title = "{Physical Processes in Gaseous Nebulae. III. The Balmer Decrement}",
    journal = {\apj},
    year = 1938,
    volume = {88},
    pages = {52},
    doi = {10.1086/143959}
}

@ARTICLE{2005A&A...440..995S,
    author = {{Skopal}, A.},
    title = "{Disentangling the composite continuum of symbiotic binaries. I. S-type systems}",
    journal = {\aap},
    year = 2005,
    volume = {440},
    pages = {995--1031},
    doi = {10.1051/0004-6361:20034262}
}

@ARTICLE{2019MNRAS.483.5077A,
    author = {{Akras}, S. and {Leal-Ferreira}, M. L. and
              {Guzman-Ramirez}, L. and {Ramos-Larios}, G.},
    title = "{A machine learning approach for identification and classification of symbiotic stars using 2MASS and WISE}",
    journal = {\mnras},
    year = 2019,
    volume = {483},
    pages = {5077--5104},
    doi = {10.1093/mnras/sty3359}
}

@ARTICLE{2026ApJS..285...45M,
    author = {{Merc}, J. and {G{\'a}lis}, R. and {Wolf}, M.},
    title = "{New Online Database of Symbiotic Variables: Catalog and Statistical Overview of Symbiotic Binaries}",
    journal = {\apjs},
    year = 2026,
    volume = {285},
    pages = {45},
    doi = {10.3847/1538-4365/ae82ee}
}

@ARTICLE{1983ApJ...268..368E,
    author = {{Eggleton}, P. P.},
    title = "{Approximations to the radii of Roche lobes}",
    journal = {\apj},
    year = 1983,
    volume = {268},
    pages = {368--369},
    doi = {10.1086/160960}
}

@ARTICLE{1995MNRAS.272...41S,
    author = {{Storey}, P. J. and {Hummer}, D. G.},
    title = "{Recombination line intensities for hydrogenic ions -- IV. Total recombination coefficients and machine-readable tables for Z=1 to 8}",
    journal = {\mnras},
    year = 1995,
    volume = {272},
    pages = {41--48},
    doi = {10.1093/mnras/272.1.41}
}

@ARTICLE{1982ApJ...254..507A,
    author = {{Aaronson}, M. and {Liebert}, J. and {Stocke}, J.},
    title = "{Discovery of carbon stars in the Draco dwarf spheroidal galaxy}",
    journal = {\apj},
    year = 1982,
    volume = {254},
    pages = {507--514},
    doi = {10.1086/159760}
}

@ARTICLE{2018MNRAS.473..440S,
    author = {{Saeedi}, S. and {Sasaki}, M. and {Ducci}, L.},
    title = "{XMM--Newton study of the supersoft symbiotic system Draco C1}",
    journal = {\mnras},
    year = 2018,
    volume = {473},
    pages = {440--446},
    doi = {10.1093/mnras/stx2354}
}

@ARTICLE{2021MNRAS.505.6121M,
    author = {{Munari}, U. and {Traven}, G. and {Masetti}, N. and
              {Valisa}, P. and {Righetti}, G.-L. and
              {Hambsch}, F.-J. and {Frigo}, A. and
              {{\v{C}}otar}, K. and {De Silva}, G. M. and
              {Freeman}, K. C. and {Lewis}, G. F. and
              {Martell}, S. L. and {Sharma}, S. and
              {Simpson}, J. D. and {Ting}, Y.-S. and
              {Wittenmyer}, R. A. and {Zucker}, D. B.},
    title = "{The GALAH survey and symbiotic stars -- I. Discovery and follow-up of 33 candidate accreting-only systems}",
    journal = {\mnras},
    year = 2021,
    volume = {505},
    pages = {6121--6154},
    doi = {10.1093/mnras/stab1620}
}

@article{2022AJ....164..126A,
    author = {{Anguiano}, Borja and {Majewski}, Steven R. and
              {Stassun}, Keivan G. and {Badenes}, Carles and
              {Daher}, Christine Mazzola and {Dixon}, Don and
              {Allende Prieto}, Carlos and {Schneider}, Donald P. and
              {Price-Whelan}, Adrian M. and {Beaton}, Rachael L.},
    title = {White Dwarf Binaries across the H-R Diagram},
    journal = {\aj},
    year = {2022},
    volume = {164},
    number = {4},
    pages = {126},
    doi = {10.3847/1538-3881/ac8357}
}

@inproceedings{2007ASPC..372..397M,
  author    = {Mohamed, S. and Podsiadlowski, Ph.},
  title     = {{Wind Roche-Lobe Overflow: a New Mass-Transfer Mode for Wide Binaries}},
  booktitle = {15th European Workshop on White Dwarfs},
  editor    = {Napiwotzki, R. and Burleigh, M. R.},
  series    = {Astronomical Society of the Pacific Conference Series},
  volume    = {372},
  year      = {2007},
  pages     = {397--400},
  publisher = {Astronomical Society of the Pacific},
  address   = {San Francisco, CA},
  adsurl    = {https://ui.adsabs.harvard.edu/abs/2007ASPC..372..397M}
}

@article{2012BaltA..21...88M,
  author  = {Mohamed, S. and Podsiadlowski, Ph.},
  title   = {{Mass Transfer in Mira-type Binaries}},
  journal = {Baltic Astronomy},
  year    = {2012},
  volume  = {21},
  number  = {1--2},
  pages   = {88--96},
  doi     = {10.1515/astro-2017-0362},
  adsurl  = {https://ui.adsabs.harvard.edu/abs/2012BaltA..21...88M}
}

\end{document}